\documentclass[reprint,amsmath,amssymb,aps,superscriptaddress,prl,longbibliography]{revtex4-2}

\usepackage{graphicx}
\usepackage{xcolor}
\usepackage{dcolumn}
\usepackage{bm}
\usepackage{booktabs}
\usepackage{sidecap}
\usepackage{ulem}

\sidecaptionvpos{figure}{t}
\usepackage[pdftex,bookmarks,colorlinks,breaklinks]{hyperref} 
\hypersetup{linkcolor=red,citecolor=blue,filecolor=dullmagenta,urlcolor=blue} 
\hypersetup{pdftoolbar=true,pdfpagemode=UseNone,pdfstartview=FitH, colorlinks=true,extension=}

\newcommand{\mair}{\dot{m}_\text{air}}

\begin{document}

\title[Acoustic realization of controllable spin reversal]{Acoustic realization of controllable spin reversal}

\author{Francis Pagaud}
\affiliation{CAPS Laboratory, Department of Mechanical and Process Engineering, ETH Zürich, 8092 Zürich, Switzerland}

\author{Xinxin Guo}
\affiliation{CAPS Laboratory, Department of Mechanical and Process Engineering, ETH Zürich, 8092 Zürich, Switzerland}

\author{Nicolas Noiray}
\email[]{Contact author: noirayn@ethz.ch}
\affiliation{CAPS Laboratory, Department of Mechanical and Process Engineering, ETH Zürich, 8092 Zürich, Switzerland}

\date{\today}
\begin{abstract}
We report the experimental realization and numerical simulation of the flow-controlled spin reversal of a self-oscillating aeroacoustic mode in an axisymmetric cavity. The mode, which is evanescent in the air supply and outlet ducts, keeps its mean amplitude constant during the reversals. Reflectional symmetry is broken
by an azimuthal mean flow, which enables robust control of the spinning wave direction. The evolution of the spinning mode state is also modeled with coupled Langevin equations, whose simulated realizations and statistics are in excellent agreement with the experimental data. This device opens the way for nonlinear acoustic metamaterials composed of networks of such spin-carrying acoustic
meta-atoms.\end{abstract}
\maketitle

\paragraph{\label{sec:intro}Introduction—} Lifting spin-degeneracy through mirror symmetry breaking is a fundamental topic across modern physics, from condensed matter to optics: electromagnetic circulators~\cite{mahoney_chip_2017}, magnetic tunnel junctions~\cite{maciel_magnetic_2020}, Josephson junctions~\cite{reynoso_spin-orbit-induced_2012,coraiola_spin-degeneracy_2024}, correlated metals~\cite{fu_parity-breaking_2015,harter_parity-breaking_2017}, optical ring cavities~\cite{megyeri_directional_2018,xu_spontaneous_2021}, and Andreev spin qubits~\cite{chtchelkatchev_andreev_2003,pita-vidal_direct_2023}.
In fluid mechanics, symmetry breaking drives mode selection~\cite{crawford_symmetry_1991}, and  reversals of spinning waves can occur in toroidal plasmas~\cite{camenen_experimental_2017}, liquid-metal dynamos~\cite{monchaux_von_2009}, incompressible swirling flows~\cite{Gallaire2003223,Oberleithner2014156,Pasche2018,Douglas2022}, Rayleigh-Bénard convection~\cite{Favier2020}, helical wavepackets in subsonic~\cite{Cavalieri2012388} and supersonic~\cite{Lee2024} jets, and annular combustion chambers~\cite{noiray_dynamic_2013,worth_modal_2013,indlekofer_spontaneous_2022}. Subsonic cavity flows sustaining self-oscillations are ubiquitous and well studied, for predicting whistling~\cite{Lacombe20112662,Auregan2026} and for creating acoustic analogues of electromagnetic phenomena such as the Autler-Townes splitting~\cite{Auregan2024}, but these modes are axisymmetric and carry no spin. Studies on spinning aeroacoustic modes are far scarcer, but cavity flows were recently shown to emulate Zeeman splitting with spinning waves~\cite{Pedergnana2024,faure-beaulieu_self-sustained_2023-1}. However, only one spin direction was supported upon increasing the mass flow rate. Here, we demonstrate with a specially designed whistle that a swirled annular jet can sustain both spin directions at the same self-oscillation amplitude, robustly selected by a monotonic change of the injected mass flow, forming a controllable two-spin-state system.\\
\begin{figure}
\centering
\includegraphics[width=0.46\textwidth]{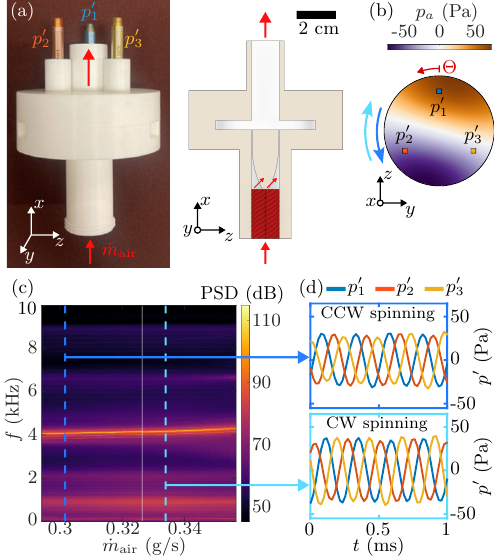}
\caption{(a) Side view and longitudinal cross-section of the spinning wave whistle, whose deep cylindrical cavity is equipped with three flush-mounted microphones at a radius of 18\,mm to record pressure fluctuations $p'_n$. (b) Transverse cross-section of the cavity showing an instantaneous snapshot of the reconstructed  acoustic pressure field. (c) Power spectral density of $p'_1$ as a function of the air mass flow rate $\mair$. (d) Time traces $p'_n$ for $\mair=0.302$ and 0.334 g/s.}
\label{fig:exp_setup}
\end{figure} 
\begin{figure}
\centering
\includegraphics[width=0.48\textwidth]{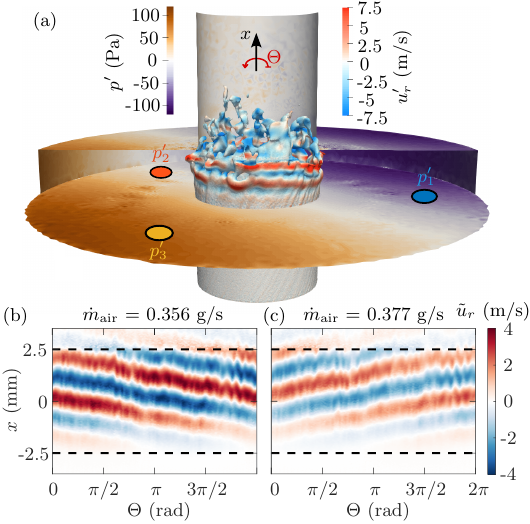}
\caption{(a) Instantaneous snapshot of the pressure fluctuations $p'$ on the cavity walls and of the axial velocity isosurface $u_x=8$\,m/s, colored by the fluctuating component of the radial velocity $u'_r$. (b) Coherent component of the radial velocity $\tilde{u}_r$ along a cylindrical cut at $r=6.75$\,mm, for $\mair=0.356$\,g/s, and (c) for $\mair=0.377$\,g/s. Dashed lines indicate the upstream and downstream deep cavity edges.}
\label{fig:les}
\end{figure}
\textit{Experimental demonstration of spin reversal}\textemdash Figure~\ref{fig:exp_setup} presents the additively-manufactured special whistle designed to host self-oscillating azimuthal acoustic modes, whose spinning direction can be controlled solely by the air mass flow, while preserving the self-oscillation amplitude. These modes are trapped in a deep cylindrical cavity (height 5\,mm, diameter $2R=50\,$mm) located at the center of the whistle, and are evanescent in the upstream and downstream ducts. Upstream of the cavity, the inlet section consists of a 25-mm-long swirler and an annular converging duct, producing an annular swirled jet in the cavity center of 0.5 mm width and outer radius $R_\mathrm{out}=7\,$mm. The swirler imparts a positive azimuthal velocity component to the flow. Downstream of the cavity, the air exits the whistle through a 14-mm-wide and 40-mm-long outlet duct. The mass flow rate $\mair$ is set using a mass flow controller (Bronkhorst Flexi-Flow), from $0.295$ to $0.364$\,g/s. Pressure fluctuations $p'$  inside the cavity are recorded using three microphones (GRAS 46BD-FV) spaced 120$^\circ$ apart, at a sampling rate of 51.2\,kHz. Each measurement lasts 30\,s: the mass flow is ramped from zero to its setpoint  within 0.1 s, held there for the remainder of the 30 s, and returned to zero afterwards. The power spectral density (PSD) of the acoustic pressure $p'_1$ shown in  Fig.~\ref{fig:exp_setup}c for a wide range of fixed $\mair$ highlights the existence of a self-oscillating aeroacoustic mode, whose frequency $\Omega/2\pi \approx 4.2\,$kHz slightly increases with $\mair$. Crucially, the spin reversal occurs at $\mair=\dot{m}_\text{sr} = 0.326\,$g/s (white solid line in Fig.~\ref{fig:exp_setup}c), while the acoustic amplitude remains constant and the frequency changes only  slightly  by about $20\,$Hz. Small side peaks around the fundamental  frequency emerge as a consequence of nonlinear interactions between the dominant $4.2\,$kHz aeroacoustic limit cycle and a low-frequency mode resonating at 130\,Hz for all mass flow rates. Acoustic pressure time traces at $\mair = 0.302$ and $0.334\,$g/s are shown in Fig.~\ref{fig:exp_setup}d, corresponding to the dark blue and light blue dashed lines in Fig.~\ref{fig:exp_setup}c, respectively. The phase difference between signals demonstrates that the self-oscillating mode spins in the counter-clockwise (CCW, i.e., co-swirl in the present geometry) direction for $\mair<\dot{m}_\text{sr}$, and in the opposite, clockwise (CW, counter-swirl) direction for $\mair>\dot{m}_\text{sr}$.\\
\indent \textit{Numerical simulation of spin reversal}\textemdash Compressible Large-Eddy Simulations (LES)  were performed to unravel the complex flow associated with the self-oscillating aeroacoustic spinning mode. Details about the computational domain and the solver are provided in Appendix~A. Both the aeroacoustic limit cycle and the spin reversal are successfully obtained with the simulation. The critical mass flow at which the latter occurs is 10\% larger than the one observed experimentally which is attributed to the simplification of the simulated domain geometry, which does not include the swirler and the open environment at the end of the outlet duct. A three-dimensional visualization of the self-oscillating aeroacoustic mode is shown in Fig.~\ref{fig:les}a. The pressure and velocity fields are decomposed into a mean and zero-mean fluctuating components as in \cite{Hussain1972241}: $q(\bm{x},t)=\bar{q}(\bm{x})+q'(\bm{x},t)$, with the mean $\bar{q}(\bm{x})=\lim_{\tau\to\infty}(1/\tau)\int_0^\tau q\,\mathrm{d}t$, the coherent fluctuations $\tilde{q}=\langle q\rangle-\bar{q}$, and the turbulent fluctuations $\check{q}=q-\langle q\rangle$, where $\langle q(\bm{x},t)\rangle=\lim_{N\to\infty}(1/N)\sum_{n=0}^{N-1} q(\bm{x},t+2\pi n/\Omega)$ and $q'=\tilde{q}+\check{q}$. The instantaneous snapshot of the annular jet, visualized with  the isosurface of the axial velocity  $u_x = 8$\,m/s colored  by the fluctuating component of the radial velocity $u'_r$, and of the pressure fluctuations $p'$ on the cavity walls, shows the  strong, coherent fluctuations of the annular jet. They result from the self-oscillation at 4\,kHz of the first azimuthal eigenmode, whose spinning direction is in agreement with the experiments. More specifically, Fig.~\ref{fig:les}b and \ref{fig:les}c show the coherent component of the flow velocity $\tilde{u}_r$ at $r = 6.75$\,mm (middle of the annular jet) for $\dot m_\text{air} = 0.356$\,g/s and $\dot m_\text{air} = 0.377$\,g/s, which correspond to self-oscillating aeroacoustic modes spinning in the co-swirl and counter-swirl directions, respectively. 
\begin{figure*}
\centering
\includegraphics[width=0.97\textwidth]{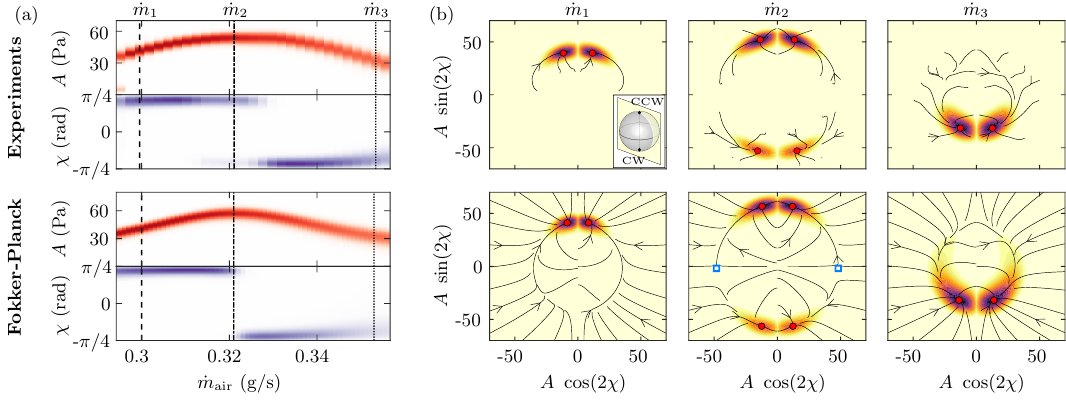}
\vspace{-2mm}
\caption{(a) Marginal PDFs of the state variables $A$ and $\chi$ as
functions of $\mair$. (b) Joint PDFs of $A$ and $\chi$ and averaged
streamlines in a meridional cut of the Bloch sphere representation,
for $\dot{m}_1 = 0.300~\mathrm{g/s}$, $\dot{m}_2 = 0.321~\mathrm{g/s}$, and $\dot{m}_3 = 0.353~\mathrm{g/s}$. The top row corresponds to experimental data, and the bottom row to the steady solutions of the Fokker-Planck equation. Red circles and blue squares correspond to the attractors and saddle points of the minimal model, respectively.}
\label{fig:pdf}
\end{figure*}
In both cases, the constructive interaction between the first azimuthal acoustic eigenmode of the cavity, whose pressure field $p_\text{a}(r, \Theta)$ is approximated in Fig.~\ref{fig:exp_setup}b by $F(r,\Theta)=J_1(r a_{1,0}/R) \cos(\Theta)$ with $J_1$ the Bessel functions of the first kind and $a_{1,0}$ the first zero of its derivative, and the annular jet involves one of the two helical aerodynamic modes of radius-normalized azimuthal wavenumber $\pm1$ with an axial wavelength that is about 40\% of the cavity height. The presence of the mean swirl breaks the degeneracy of these modes, and surprisingly, there exists a massflow threshold below (resp. beyond) which the mode winding with (resp. against) the underlying swirl interacts more strongly with the acoustic mode and leads to a CCW (resp. CW) spinning aeroacoustic self-oscillating mode. In striking contrast with the present annular-jet configuration, no such threshold exists in the axisymmetric cavity with a round central jet investigated in \cite{faure-beaulieu_self-sustained_2023-1}, where the self-oscillating aeroacoustic mode of the round jet systematically spins against the mean swirl. Finally, it is essential to stress that the amplitude of the self-oscillating mode does not change when this threshold is crossed. A video of the simulated spin reversal, obtained by rapidly ramping the massflow through the threshold, is provided in the supplemental material.

\indent \textit{Statistics of the aeroacoustic mode state}\textemdash The quasi-harmonic time traces and the PSD shown in Fig.~\ref{fig:exp_setup}d indicate that the aeroacoustic self-oscillator exhibits a time-scale separation between a fast acoustic oscillation and the slow evolution of its amplitude and phase. This separation is exploited here by the method of averaging~\cite{krylov_1950}. It could be
combined with the projection of the aeroacoustic field onto the corresponding pair of degenerate eigenmodes of the axisymmetric cavity, which would reduce the analysis of the field to two amplitudes and two phases, as done for thermoacoustic limit cycles in, e.g., \cite{noiray_dynamic_2013,Ghirardo2013}. Alternatively, the state of the aeroacoustic mode is defined here by four other observables, a single positive amplitude $A$ and three angles ($\theta$, $\chi$, $\varphi$), by using the quaternion-based ansatz proposed in \cite{ghirardo_quaternion_2018}. The acoustic pressure field in the cavity is defined by
\begin{equation}
    \frac{p_\text{a}(r,\Theta,t)}{F(r,\Theta)} = A(t)\operatorname{Re}\left(e^{i\left[\theta(t)-\Theta\right]}e^{-k\chi(t)}e^{j\left[\Omega t+\varphi(t)\right]}\right),
    \label{eq:p_quaternion}
\end{equation}
\noindent where the real-valued state variables  $A$, $\theta$, $\chi$ and $\varphi$ vary slowly compared to the acoustic period $T=2\pi/\Omega$, and $i$, $j$ and $k$ are the quaternion imaginary units. The instantaneous  polarization of the aeroacoustic mode is defined by $\chi(t)$: $\chi = 0$ corresponds to a pure standing mode, $\chi = \pi/4$ (resp.\ $\chi = -\pi/4$) to the pure CCW (resp.\ CW) mode, and $0 < |\chi| < \pi/4$ to mixed modes. The instantaneous orientation of the mode's standing component is defined by $\theta(t)$, while the angle $\varphi(t)$ defines the slow temporal phase drift. The time evolution of these state variables is extracted from the measured $p'_i(t)$ using the post-processing method of \cite{ghirardo_quaternion_2018}. Statistics are aggregated over 30 repetitions of the 30\,s measurement for each mass flow rate to obtain converged probability density functions (PDFs); a 30\,s pause between  measurements allows the cavity flow to fully decay, avoiding bias in the initial conditions of the next realization. Since the aeroacoustic mode in the present whistle remains mostly in mixed-mode states close to pure spinning, we focus on the dynamics of $A$ and $\chi$. Their PDFs at each mass flow rate are presented in Fig.~\ref{fig:pdf}a (top row). Both exhibit a small variance, with $A$ varying smoothly over the mass flow range, attaining its maximum near $\dot{m}_\text{sr}$, while $\chi$ exhibits two distinct branches: a quasi-pure CCW mode for $\dot{m}_\text{air} < \dot{m}_\text{sr}$ and a quasi-pure CW mode for $\dot{m}_\text{air} > \dot{m}_\text{sr}$. In the vicinity of $\dot{m}_\text{sr}$, both spinning directions occur with finite probability. 
\begin{figure*}
\centering
\includegraphics[width=0.97\textwidth]{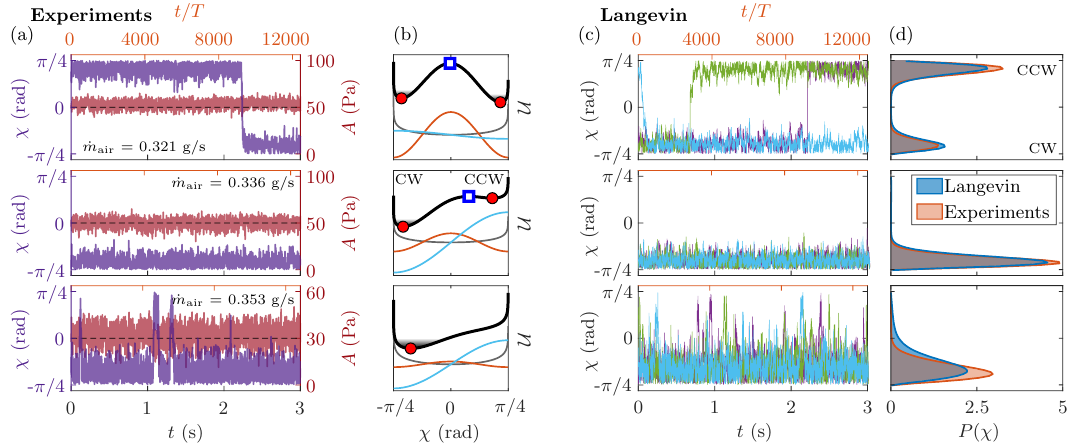}
\vspace{-2mm}
\caption{(a)~Evolution of the state variables $\chi$ (purple) and $A$ (red) over 3\,s from one of the 30\,s experimental records, for three selected values of $\dot{m}_\text{air}$. (b)~Potential landscape $\mathcal{U}$ (black), which governs the univariate approximation of the $\chi$ dynamics, together with its contributions from the nonlinear saturation term (red), the reflectional asymmetry term (blue), and the deterministic term resulting from the averaging of the additive stochastic forcing (gray). For each $\dot{m}_\text{air}$, the model parameters were identified from the statistics of the bivariate signal $[A(t),\chi(t)]$ using the method described in Appendix~B. The attractors and the saddle point are indicated by red circles and blue squares, respectively. The shaded zones width scales with the additive noise intensity $\Gamma/(2\Omega^2 A_0^2)$,  $A_0$ being the mean amplitude. (c)~Simulations of the univariate Langevin equation for $\chi$, with the model parameters identified for the three selected mass flow rates. (d)~Corresponding PDFs overlaid on the experimental PDFs.}
\label{fig:FP_space}
\end{figure*}
Adopting a Bloch sphere representation where the poles correspond to the pure spinning states, as proposed in  \cite{ghirardo_quaternion_2018} and subsequently used in, e.g., \cite{faure-beaulieu_symmetry_2020,faure-beaulieu_imperfect_2021}, the experimental joint PDFs of $A$ and $\chi$ are presented  in the top row of Fig.~\ref{fig:pdf}b for three selected mass flow rates $\dot{m}_1 = 0.300\,$g/s, $\dot{m}_2 = 0.321\,$g/s and $\dot{m}_3 = 0.353\,$g/s.  Streamlines towards the attractors and close to the saddle points, obtained from the statistical analysis of the bivariate signal $[A(t),\chi(t)]$, are also shown in Fig.~\ref{fig:pdf}b. Beyond the spin reversal occurring for a monotonic change of the air mass flow, a surprising observation is that the amplitude of the self-oscillating mode does not vary when this reversal occurs. Furthermore, as the mass flow rate is varied, the potential landscape of the system, which governs its attractors, saddle points and repeller, does not exhibit
an intermediate shape that would favor standing states. At a fixed mass flow rate near $\dot{m}_\text{sr}$, the sporadic change of spin from CCW to CW is not accompanied by a passage through standing modes, in stark contrast with the periodic changes of thermoacoustic mode state in \cite{faure-beaulieu_imperfect_2021}, for which transitions from  CCW to CW spin smoothly pass through mixed and purely standing states.
\paragraph{\label{sec:model}Spin reversal modeling—}The spinning wave dynamics in the whistle is  modeled by building upon \cite{noiray_dynamic_2013,faure-beaulieu_symmetry_2020,faure-beaulieu_self-sustained_2023-1}, where acoustic self-oscillations of a transverse mode in an axisymmetric cavity were  described by a one-dimensional wave equation along $\Theta$ for the averaged acoustic pressure:
\begin{equation}
    \frac{\partial^2\mathcal{P}}{\partial t^2} -
    \frac{c^2}{R^2}\frac{\partial^2\mathcal{P}}{\partial \Theta^2} =
    \frac{\partial}{\partial t}\left(\beta\mathcal{P} -
    \kappa\mathcal{P}^3\right) - \alpha\frac{\partial\mathcal{P}}
    {\partial t} + \Xi(\Theta,t),
    \label{eq:wave_prop_simple}
\end{equation}
where $\mathcal{P}(\Theta,t) = R^{-1}\int_0^R p_\text{a}(r,\Theta,t)\,\mathrm{d}r$ is the acoustic pressure averaged along the radius at azimuth $\Theta$, $c$ is the speed of sound, and for the present case of the first azimuthal mode, the oscillation frequency satisfies the equality $\Omega=c/R$. In Eq.~(\ref{eq:wave_prop_simple}), $\alpha>0$ is the linear damping coefficient of the cavity in the absence of flow, while $\beta$ and $\kappa$ are the linear gain (or loss) and positive nonlinear saturation coefficients of a cubic approximation of the local jet response to the  acoustic pressure forcing, obtained by truncating its Taylor expansion at leading order. Both coefficients result from the constructive or destructive interactions between the aerodynamic modes of the annular jet and the acoustic field. Physically, they encapsulate the amplitude-dependent acoustic power exchanged with the flow, which originates from the spatio-temporal integration of the projection of the fluctuating component of the vortex force onto the acoustic velocity field $\boldsymbol{u}_\text{a}$ \cite{Howe1980407,boujo_processing_2020}. The vortex force is the
product of the mean density $\bar{\rho}$ and the Lamb vector, $\bar{\rho}\left(\boldsymbol{u}\times\boldsymbol{\omega}\right)$, with $\boldsymbol{\omega} = \boldsymbol{\nabla}\times\boldsymbol{u}$ the vorticity; it is itself governed by the aerodynamic modes of the
annular jet. In the present model, $\beta$ and $\kappa$ are considered real, because the imaginary, i.e. reactive, component of the jet response to acoustic forcing, which influences the self-oscillation frequency, is not needed to explain the spin reversal. For the same reason of keeping the model minimal, the imperfections of the real whistle, i.e. deviations from perfect rotational symmetry of the geometry, which may be accounted for via an azimuthal dependence of $\beta$ and $\kappa$ as in \cite{faure-beaulieu_imperfect_2021}, were not incorporated: the spin reversal replicated by our LES in a perfectly symmetric domain demonstrates that an explicit real-world breaking of rotational symmetry is not responsible for the spin selection. Lastly, $\Xi$ is a local stochastic forcing term resulting from the turbulence-induced perturbations of the coherent aeroacoustic dynamics; it is modeled as Gaussian white noise of intensity~$\Gamma$. 
Starting from the full Langevin model for the state variables of Appendix B in \cite{faure-beaulieu_symmetry_2020}, obtained by projecting Eq.~\eqref{eq:wave_prop_simple} onto the first azimuthal eigenmode and applying stochastic averaging, we retain in the equation for $\chi$ a single additional term combining the effects of a mean azimuthal flow and a delay in the jet response to acoustic perturbations, leading to the following minimal model:
\begin{align}
    \dot{A} &= \nu A - \frac{3\kappa}{64}A^3\left[5+\cos(4\chi)\right]
    + \frac{3\Gamma}{4\Omega^2A} + \zeta_A,
    \label{eq:A}\\
    \dot{\chi} &= \frac{3\kappa}{64}A^2\sin(4\chi) +
    \psi\cos(2\chi) - \frac{\Gamma\tan(2\chi)}{2\Omega^2A^2} +
    \frac{\zeta_\chi}{A}, \label{eq:chi}
\end{align}
\noindent with $\nu = (\beta-\alpha)/2$ the linear growth rate, $\zeta_A$ and $\zeta_\chi$ two uncorrelated Gaussian white-noise sources of equal intensity $\Gamma/(2\Omega^2)$, and $\psi\cos(2\chi)$ the term governing the reflectional symmetry breaking. The model parameters are then identified from the experimental data for each $\mair$ using the method presented in
\cite{noiray_dynamic_2013,noiray_linear_2016,boujo_processing_2020,indlekofer_spontaneous_2022} and detailed in Appendix B. The Fokker-Planck (FP) equation for the joint PDF of $A$ and $\chi$
corresponding to the coupled Langevin equations~\eqref{eq:A} and~\eqref{eq:chi} is then time-marched numerically from an approximate initial condition until stationarity, using these parameters. The resulting PDFs, displayed in Fig.~\ref{fig:pdf}, accurately reproduce the curved shape of the marginal PDF of $A$ and the bimodal marginal PDF of $\chi$ near $\dot m_\text{sr}$, as well as the joint PDFs for  three selected $\mair$ presented in Fig.~\ref{fig:pdf}b. Additionally, the streamlines obtained from the drift terms of the FP equation, also shown in Fig.~\ref{fig:pdf}b, are in good agreement with the experimental ones. Given that $A$ has a small variance over the range of explored $\mair$, the spin reversal can be further investigated by considering the decoupled Langevin equation for $\chi$, in which $A$ is approximated by its mean value $A_0$. It takes the form $\dot{\chi} = -\mathrm{d}\mathcal{U}/\mathrm{d}\chi + \zeta_\chi/A_0$,
with the potential \begin{equation}
    \mathcal{U} = \frac{3\kappa A_0^2\cos(4\chi)}{256} -
    \frac{\psi\sin(2\chi)}{2} -
    \frac{\Gamma\ln\!\left(\cos(2\chi)\right)}{4\Omega^2A_0^2}.
    \label{eq:potential}
\end{equation}
The experimental time traces of the polarization angle $\chi$ shown in Fig.~\ref{fig:FP_space}a illustrate the three typical regimes observed at selected $\mair$. They are captured with excellent agreement by this univariate description of $\chi$, through (i) time marching of the Langevin equation with the identified parameters (numerical details in Appendix C), shown in Fig.~\ref{fig:FP_space}c, (ii) the shape of the potential landscape $\mathcal{U}$ shown in Fig.~\ref{fig:FP_space}b, and (iii) the corresponding PDF shown in Fig.~\ref{fig:FP_space}d. For $\mair = 0.321$~g/s, close to $\dot m_\text{sr}$, rare reversals occur due to the coexistence of two attractors in the quasi-symmetric double-well potential and a sufficiently intense stochastic forcing for inducing sporadic crossing of the potential barrier. For $\mair = 0.336$~g/s, $\mathcal{U}$ is strongly asymmetric and the noise intensity is too small for spin reversal to be observed. For $\mair = 0.353$~g/s, the potential barrier has disappeared because of the stronger relative contribution of the second term in Eq.~\eqref{eq:potential}, which accounts for the bias induced by the azimuthal flow and the delay of the jet response. Brief reversals are nevertheless observed at this mass flow, induced by the high intensity of the turbulence-induced stochastic forcing. Finally, the close match between the PDFs of this univariate description and the experimental marginal PDFs of $\chi$
demonstrates the reliability of the minimal model for spin selectivity.
\paragraph{\label{sec:conclusion}Conclusions—} We have presented a whistle that hosts spinning self-oscillating aeroacoustic modes and whose spin selection can be controlled by the steady air mass flow. Simulations of the spin reversal using the compressible Navier-Stokes equations unravel the helical structure of the aeroacoustic mode. The spin selectivity is also predicted by a minimal model of coupled Langevin equations describing the instantaneous state of the mode, which reproduces the erratic spin reversals observed at the critical mass flow rate separating the two robust opposite spin states. Beyond its intrinsically interesting nonlinear dynamics, this whistle can be equipped with ports and used as a two-state acoustic meta-atom in nonlinear acoustic metamaterials.
\paragraph{\label{sec:conclusion}Data availability—}The data that support the findings of this article are available from the authors upon reasonable request.

\bibliography{AAI_article}

\appendix*
\newpage

\section*{End Matter}
In this End Matter, we provide details about the computational setup of the compressible flow simulations, the method to identify the model parameters from the experimental data, and the numerical integration of the Langevin equation for $\chi$.\\
 
\begin{figure}
\centering
\includegraphics[width=0.35\textwidth]{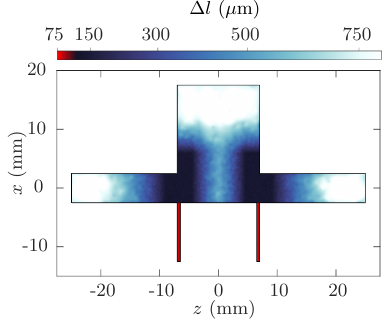}
\caption{Longitudinal cross-section ($y = 0$) of the three-dimensional axisymmetric computational domain showing the resolution of the unstructured mesh.}
\label{fig:mesh}
\end{figure}

\textit{Appendix A: Computational setup}\textemdash LES were performed using the explicit massively-parallel code AVBP \cite{Schönfeld19991378}, which solves the compressible Navier-Stokes (NS) equations. Figure~\ref{fig:mesh} shows a longitudinal cross-section ($y = 0$) of the computational domain and its unstructured mesh, which has 7.5~million cells, with sizes ranging from $\Delta l = 75\,\mu$m in the annular inlet duct to $\Delta l = 750\,\mu$m in the cylindrical outlet duct. NS Characteristic Boundary Conditions (NSCBC) \cite{selle_actual_2004} are imposed at the inlet and outlet of the domain. At the former boundary ($x=-12$ mm), a Poiseuille profile is imposed on the axial velocity component  $u_x$, superimposed with a CCW azimuthal component of $u_\Theta = 0.7 u_x$. At the outlet, the reference pressure is set to atmospheric value. The domain does not include the swirler and the convergent upstream of the annular gap, nor the opening to the outside environment at the outlet of the duct downstream of the cavity. This truncated simulation domain enabled a significant reduction of the computational cost, while preserving the ingredients needed to reproduce the spin reversal of the self-oscillating aeroacoustic mode in the axisymmetric cavity. The walls are modeled with a no-slip isothermal law of the wall for the unresolved boundary layer. 
The convective terms are discretized with a third order in time and space Two-step Taylor Galerkin ‘C’ (TTGC) scheme \cite{Colin2000338}, with the Sigma model for the subgrid-scale turbulence \cite{Nicoud2011}. Simulations were initiated in a quiescent domain with air at ambient
temperature and stopped after about  $60\,\mathrm{ms}$ of steady aeroacoustic self-oscillations, for a computational cost of ${\sim}8000$ CPU-hours. The LES fidelity is ensured by a subgrid-scale to laminar viscosity ratio $\nu_\text{sgs}/\nu_\text{lam}<1$ in the high-resolution inlet and annular jet regions.

\begin{figure}
\centering
\includegraphics[width=0.48\textwidth]{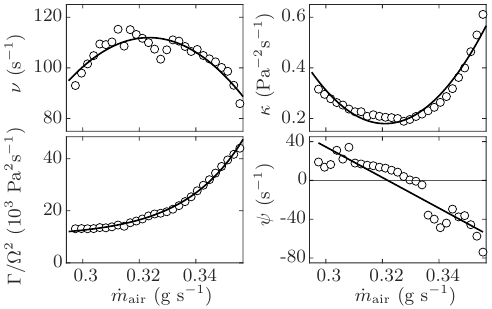}
\caption{Identified model parameters $\nu$, $\kappa$, $\Gamma/\Omega^2$ and $\psi$ as a function of $\mair$. Continuous lines show the
quadratic and linear regressions of the model parameters as function of $\mair$.}
\label{fig:SysIdOutput}
\end{figure}

\textit{Appendix B: Parameters identification}\textemdash For each mass flow rate, the model parameters are identified using a method that exploits the inherent stochastic forcing, which drives the system away from its deterministic trajectory, thereby revealing the shape of the underlying potential
landscape, which would otherwise remain hidden. This approach was developed for systems governed by Langevin equations \cite{Friedrich201187}, with successful applications to turbulence \cite{Friedrich1997863}, financial markets \cite{Friedrich20005224}, epileptic brain dynamics \cite{Prusseit2007}, wind energy \cite{Milan2013} and hydrodynamic instabilities \cite{Boujo2025}. The method was later extended to weakly nonlinear self-oscillators subject to additive and multiplicative stochastic forcing, and applied to thermoacoustic and aeroacoustic limit cycles in turbulent flows \cite{noiray_dynamic_2013,noiray_linear_2016,boujo_processing_2020,indlekofer_spontaneous_2022}. Given that $A$ and $\chi$ exhibit a relatively low variance, the identification of the model parameters can be reliably performed (i) by considering their finite-time jump moments
\begin{align}
M_{A,\tau}^{(n)}(A) &= \int_0^\infty (a-A)^n\,P(a,t+\tau|A,t)\,\mathrm{d}a \label{eq:MA}\\
M_{\chi,\tau}^{(n)}(\chi) &= \int_{-\pi/4}^{\pi/4} (X-\chi)^n\,P(X,t+\tau|\chi,t)\,\mathrm{d}X,
\end{align}
defined via the conditional probabilities $P(a,t+\tau|A,t)$ and $P(X,t+\tau|\chi,t)$ in a univariate sense, to estimate the coefficients of the Kramers-Moyal expansions $D_{A}^{(n)}=\lim_{\tau\rightarrow 0} M_{A,\tau}^{(n)}/(n!\,\tau)$ and $D_{\chi}^{(n)}=\lim_{\tau\rightarrow 0} M_{\chi,\tau}^{(n)}/(n!\,\tau)$, and (ii) by decoupling the Langevin equations of $A$ and $\chi$, i.e. using the mean values $A_0$ and $\chi_0$ in the equations for $\chi$ and $A$, respectively, as in \cite{indlekofer_spontaneous_2022}. 
\begin{figure*}[t]
\centering
\includegraphics[width=\textwidth]{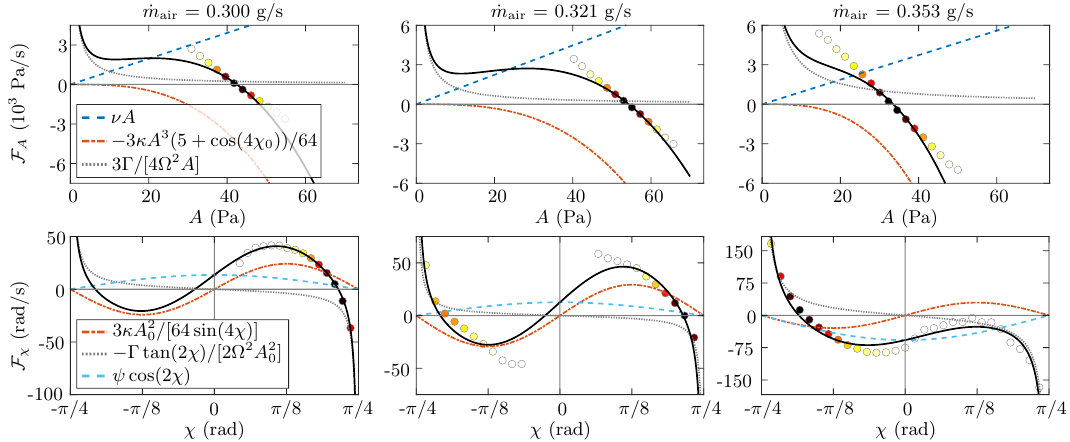}
\caption{Fitting of $D_A^{(1)} = \mathcal{F}_A$ and $D_\chi^{(1)} = \mathcal{F}_\chi$ using the extrapolated $\lim_{\tau\rightarrow 0} M_{A,\tau}^{(1)}/\tau$ and $\lim_{\tau\rightarrow 0} M_{\chi,\tau}^{(1)}/\tau$ weighted by $P(A)$ and $P(\chi)$, the latter defining the colour of the dots.}
\label{fig:SysIdExample}
\end{figure*}
The Kramers-Moyal coefficients are extrapolated from $M_{A,\tau}^{(n)}$ and $M_{\chi,\tau}^{(n)}$ computed from the data for $\tau \in [0.5, 3]$~ms, which satisfies the validity criterion of \cite{Bonciolini2017,boujo_processing_2020}: $\tau \geq 2/\Delta f = 0.5$~ms, where $\Delta f=4000$\,Hz is the width of the bandpass filter applied to $p'_i(t)$ to extract $A(t)$ and $\chi(t)$. This ensures that the estimated moments are not biased by the  bandpass filtering which allows isolating the dynamics of the eigenmode of interest. Then, under the assumption that the evolution of $A$ and $\chi$ is dictated by $\dot{A} = \mathcal{F}_A(A) + \zeta_A$ and $\dot{\chi} = \mathcal{F}_\chi(\chi) + \zeta_\chi/A_0$, with
\begin{align}
\mathcal{F}_A &= C_1 A + C_2 A^3 + \frac{3\Gamma}{4\Omega^2A}
\label{eq:FA}\\
\mathcal{F}_\chi &= \frac{3\kappa}{64}A_0^2\sin(4\chi) + C_3\cos(2\chi)
- \frac{\Gamma\tan(2\chi)}{2\Omega^2A_0^2}\label{eq:Fchi}
\end{align}
and with $\zeta_A$ and $\zeta_\chi$ uncorrelated white noise of intensity $\Gamma/(2\Omega^2)$, $\Gamma$ is obtained from the relation $D_A^{(2)} = \Gamma/(2\Omega^2)$, $\Omega$ being known from the PSD of $p'_i(t)$. The remaining model parameters in Eqs.~\eqref{eq:A} and~\eqref{eq:chi}, $\nu = C_1$, $\kappa = -64C_2/(15+3\cos(4\chi_0))$ and $\psi = C_3$, are identified for each mass flow rate by a least-squares optimization of $C_1$, $C_2$ and $C_3$, based on the idealized identification relations $D_A^{(1)} = \mathcal{F}_A$ and $D_\chi^{(1)} = \mathcal{F}_\chi$,
i.e. the drift coefficients of the Fokker-Planck equations for $P(A,t)$ and $P(\chi,t)$.
The least-squares optimization includes a weighting by the stationary PDFs of $A$ and $\chi$. It is illustrated for three selected mass flow rates in Fig.~\ref{fig:SysIdExample}, and the resulting identified parameters are presented in Table~\ref{tab:sim_data}. Figure~\ref{fig:SysIdOutput} presents these identified model parameters as a function of $\mair$ across the range of Fig.~\ref{fig:exp_setup}c and \ref{fig:pdf}a. The
quadratic and linear regressions of the model parameters as function of $\mair$ shown in Fig.~\ref{fig:SysIdOutput} are used for the numerical integration of the Fokker-Planck equation.

\textit{Appendix C: Numerical integration of the Langevin equation of $\chi$}\textemdash The univariate Langevin equation for $\chi$, obtained by fixing $A$ to its mean value $A_0$ in Eq.~\eqref{eq:chi}, with the remaining parameters given in Table~\ref{tab:sim_data}, was integrated using the Euler-Maruyama scheme. Values leaving the validity range $[-\pi/4, \pi/4]$ due to the stochastic forcing were clipped at a distance of $10^{-3}$\,rad from the domain boundaries. Using a time step of $10^{-6}$\,s, the boundary correction rate was $10^{-5}$ per time step, i.e. about one correction every $10^{-1}$\,s, so that the clipping negligibly affects the simulated statistics.
~\\
\begin{table}[b]
\squeezetable
\caption{\label{tab:sim_data} Parameters used for the simulations presented in Fig. \ref{fig:FP_space}(c), and obtained from the quadratic and linear regressions presented in Fig.~\ref{fig:SysIdOutput}.}
\begin{ruledtabular}
\begin{tabular}{lccccc}
$\mair$ & $A_0$ & $\nu$ & $\kappa$ & $\psi$ & $\Gamma/\Omega^2$\\
\hline
0.321 & $53.0$ & $112$ & $0.18$ & $1.24$ & $1.69\times 10^4$\\
0.336 & $49.4$ & $109$ & $0.25$ & $-22.6$ & $2.41\times 10^4$\\
0.353 & $31.8$ & $93.6$ & $0.50$ & $-49.8$ & $4.20\times 10^4$\\
\end{tabular}
\end{ruledtabular}
\end{table}

\end{document}